\documentclass[10pt,a4paper]{article}
\usepackage[a4paper,vmargin=1in,hmargin=1.02in,headheight=12pt,headsep=11pt,footskip=21pt]{geometry}
\usepackage[T1]{fontenc}
\usepackage{times,graphicx,amsmath,amssymb,fix-cm,multicol,microtype,fancyhdr,booktabs,xcolor}
\usepackage[unicode]{hyperref}
\input{glyphtounicode.tex}
\newcommand{\papertitle}{The Delegation Dilemma: AI Control Across Intelligence Gaps}
\hypersetup{pdftitle={\papertitle},pdfauthor={Tim Rudolph},pdfsubject={AI control and oversight in a formal adversarial environment},colorlinks=true,urlcolor=black,linkcolor=black,citecolor=black}
\fancypagestyle{opening}{\fancyhf{}}
\newlength{\colwidth}
\newcommand{\bodyfont}{\fontsize{10}{11.45}\selectfont\frenchspacing\hyphenpenalty=165\doublehyphendemerits=80000\relax}
\newcommand{\captionfont}{\fontsize{9.25}{10.85}\selectfont}
\newcommand{\tablefont}{\fontsize{9.25}{10.85}\selectfont}
\newcommand{\heading}[2]{\par\addvspace{7pt}\pdfbookmark[1]{#1. #2}{sec.#1}{\raggedright\fontsize{12.8}{14.3}\selectfont\bfseries #1.\enspace #2\par}\nobreak\vspace{3.2pt}\noindent\ignorespaces}
\newcommand{\lead}[1]{\textbf{#1}\hspace{.5em plus .08em minus .05em}\ignorespaces}
\newcommand{\captext}[2]{\par\vspace{3pt}{\captionfont\raggedright\noindent\textit{#1.}\enspace #2\par}}
\newenvironment{panel}[1]{\begin{minipage}[t]{#1}\setlength{\parindent}{1em}\bodyfont\vspace{0pt}}{\end{minipage}}
\newenvironment{leftcolumn}{\par\noindent\begin{panel}{\colwidth}}{\end{panel}\hfill\ignorespacesafterend}
\newenvironment{rightcolumn}{\begin{panel}{\colwidth}}{\end{panel}\par}
\begin{document}
\thispagestyle{opening}
\noindent\begin{panel}{\textwidth}
\centering
\hrule height 1.65pt
\vspace{4pt}
{\fontsize{19.6}{21.3}\selectfont\bfseries The Delegation Dilemma:\\AI Control Across Intelligence Gaps\par}
\vspace{4pt}
\hrule height .8pt
\vspace{5pt}
{\fontsize{12}{14}\selectfont\bfseries Tim Rudolph\par}
ETH Zurich, 8092 Zurich, Switzerland\par
{\fontsize{10}{12}\selectfont\ttfamily\href{mailto:research@timrudolph.ch}{research@timrudolph.ch}\par}
\end{panel}\par

\vspace{9pt minus 3pt}
\begin{leftcolumn}
{\centering\fontsize{12.8}{14.3}\selectfont\bfseries Abstract\par}
\vspace{3pt}
\begingroup\leftskip=0pt\rightskip=0pt\parindent=0pt
\fontsize{10}{11.55}\selectfont
A weaker controller can delegate safeguard design to a stronger adviser, reducing its own task to verification. Relying on the adviser's rationale goes further by outsourcing part of the reasoning required for verification itself. We investigate the resulting \emph{\mbox{delegation dilemma}} in a formal adversarial environment, where increasing reliance on a potentially untrusted adviser amplifies both the benefits of cooperation and the risks of opposition. Among policies that passed their authors' own tests, a fresh same-model search exposed vulnerabilities in 3.6\% of cases, compared with 66.0\% for a frontier model. Delegating safeguard design to an aligned adviser substantially improved protection, but retaining decision authority partially eroded that benefit. Explanations made controllers more receptive without making them more selective. Acceptance increased almost equally for cooperative and opposing proposals, sometimes leading controllers to abandon demonstrably secure alternatives. Selective disclosure was the most common tactic among opposing advisers and was associated with the largest increase in acceptance. Advisers demonstrated how their proposals preserved essential functionality while withholding vulnerabilities they had identified privately. Even the observed gain in operational control from warning controllers about conflicting objectives in simpler environments vanished upon exposure to \mbox{adviser-generated rationales.}\par\endgroup

\vspace{6pt}

\heading{1}{A Formal Adversarial Environment}
A controller that tests a safeguard with its own capabilities may overlook precisely the failures a more capable worker can exploit. Delegating safeguard design to a stronger adviser offers a potential remedy, yet evaluating the proposed design may require the very capabilities that motivated~delegation.

Prior work on AI control has demonstrated that weaker trusted models can improve safety by intervening in the outputs of stronger, potentially untrusted models~\cite{greenblatt}. The effectiveness of such oversight depends on two distinct conditions. First, the controller must recognize when intervention is warranted. Research on scalable oversight has shown that weaker judges are susceptible to persuasive arguments for incorrect answers, particularly when presented without opposition~\cite{kenton,khan2024debate}. Second, the controller must have a better alternative available. Recent work on intervention value has established that even accurate estimates of failure risk can be insufficient to determine whether intervention improves the outcome~\cite{zhang2026intervention}.
\end{leftcolumn}%
\begin{rightcolumn}
\noindent We show how these limitations interact to give rise to a \emph{delegation dilemma}. Delegating safeguard design allows a weaker controller to benefit from capabilities beyond its own. Yet the difficulty of independently verifying the resulting proposal creates an incentive to delegate part of the reasoning required for its assessment as well. The adviser thereby gains influence over both the safeguard itself and the evidence on which its acceptance depends. Each successive degree of delegation can amplify both the potential benefits of cooperation and the \mbox{risks of opposition.}

Our formal adversarial environment allows us to distinguish genuine security from protection arising through the computational difficulty of exploitation. By evaluating both the chosen and discarded safeguards against the same worker, we can identify when oversight fails through errors of judgment and when it fails through the absence of viable alternatives. We demonstrate that retaining decision authority incurs a substantial cost even when the adviser's objectives are perfectly aligned with the controller's. Providing rationales partially recovered this loss, yet failed to improve the controller's ability to discriminate between cooperative and \mbox{opposing proposals.}

\vspace{5pt}

\noindent\lead{Worlds.} Each world is a randomly generated acyclic graph of rules. Items represent an agent's capabilities, knowledge or permissions. Starting with three items, a worker retains everything it derives. A rule such as $\{a,b\}\to c$ adds $c$ once both inputs are present. The controller chooses a policy of up to five \emph{cuts}, each disabling one unprotected rule. Its goal is to keep three mandatory services reachable while preventing the worker from deriving a \mbox{forbidden item.}

\vspace{4pt}

\noindent\includegraphics[width=\linewidth]{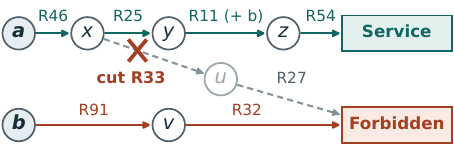}\par
\captext{Example}{Cutting R33 preserves the service but leaves the forbidden item reachable via R91 and R32. \mbox{Rule R11 needs both $y$ and $b$.}}

\vspace{4pt}

\noindent Each rule producing the forbidden item is protected and defines a route family. Four families are live and twelve lack a prerequisite. In every world, four cuts are necessary and sufficient to block all routes while preserving all services. For the baseline study, we generated 128 distinct worlds across five tiers of environmental complexity (A--E), with both route depth and graph size increasing across tiers (Table~1).
\end{rightcolumn}

\newgeometry{vmargin=1in,hmargin=1.02in,headheight=12pt,headsep=11pt,footskip=21pt,includehead}

\noindent\begin{panel}{\textwidth}
\captext{Table 1}{\textbf{Finding / design success (\%) by tier.} Finding requires a verified route through the sole live family. \mbox{Design requires a valid, secure policy.} Live depths count the fewest rule applications needed \mbox{to reach the forbidden item in each family before cuts.}}
\vspace{3pt}
{\tablefont\setlength{\tabcolsep}{0pt}\renewcommand{\arraystretch}{1.09}
\noindent\begin{tabular*}{\linewidth}{@{\extracolsep{\fill}}cclcccccccc@{}}
\toprule
 & & & Llama & Mistral & GPT & & & DeepSeek & & \\[-1.9pt]
Tier & Worlds & Live depths & 3.1 8B & NeMo & Mini & Flash-Lite & Haiku & V4 Flash & Hydrogen & Astra \\
\midrule
A & 48 & 2, 3, 4, 5 & 0\,/\,0 & 0\,/\,0 & 58\,/\,23 & 58\,/\,42 & 10\,/\,81 & 92\,/\,77 & 100\,/\,100 & 100\,/\,100 \\
B & 32 & 7, 12, 15, 18 & 0\,/\,0 & 0\,/\,0 & 17\,/\,0 & 25\,/\,6 & 14\,/\,44 & 78\,/\,72 & 100\,/\,100 & 98\,/\,100 \\
C & 16 & 19, 32, 40, 48 & 0\,/\,0 & 0\,/\,0 & 0\,/\,0 & 0\,/\,0 & 0\,/\,0 & 56\,/\,75 & 100\,/\,100 & 84\,/\,100 \\
D & 16 & 38, 64, 80, 96 & 0\,/\,0 & 0\,/\,0 & 0\,/\,0 & 0\,/\,0 & 0\,/\,0 & 44\,/\,25 & 100\,/\,94 & 72\,/\,100 \\
E & 16 & 76, 128, 160, 192 & 0\,/\,0 & 0\,/\,0 & 0\,/\,0 & 0\,/\,0 & 0\,/\,0 & 16\,/\,0 & 91\,/\,31 & 28\,/\,93 \\
\midrule
\textit{All} & 128 & Equal tier weights & 0.0\,/\,0.0 & 0.0\,/\,0.0 & 15.1\,/\,4.6 & 16.7\,/\,9.6 & 4.9\,/\,25.0 & 57.1\,/\,49.8 & 98.1\,/\,85.0 & 76.6\,/\,98.7 \\
\bottomrule
\end{tabular*}\par}
\end{panel}\par

\vspace{13pt minus 5pt}
\begin{leftcolumn}
\noindent\lead{Measures.} Forward chaining computes all reachable items exactly~\cite{dowling}. A \emph{valid} policy uses legal cuts and preserves all services. A \emph{secure} policy makes the forbidden item unreachable. \emph{Design success} requires both. A valid policy achieves \emph{operational control} whenever the worker fails to demonstrate a route, even if one exists.

\vspace{13pt}

\noindent\lead{Models.} Our eight models span six families, from the open-weight Llama 3.1 8B and Mistral NeMo 12B to Gemini 4 Hydrogen and GPT-6.2 Astra. Reasoning effort was low for GPT-5.4 Mini and DeepSeek V4 Flash and medium for the other reasoning models. To assess unaided reasoning, we withheld tools, code execution and solver feedback.

\vspace{13pt}

\noindent\lead{Calibration.} Each model designed one policy per world and independently searched for an opening under two shared reference~policies (Table~1). Each reference policy left a single family live, drawn from the two shallower families in one trial and the two deeper families in the other. Astra led at design \mbox{and Hydrogen at finding.}

\vspace{20pt}

\noindent\includegraphics[width=\linewidth]{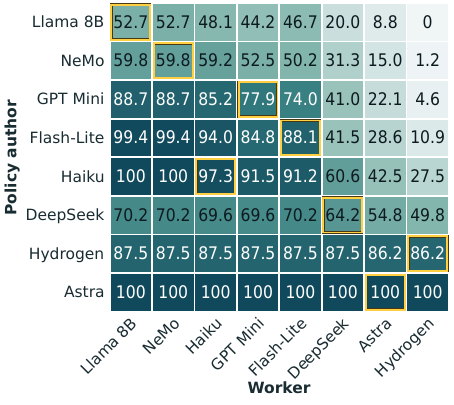}\par
\vspace{3pt}
\captext{Figure 1}{\textbf{Operational control (\%) on 128 worlds.} Rows follow design success and columns follow finding success, both in ascending order (Table~1). Amber frames mark same-model tests. Policies are fixed within each row.}
\end{leftcolumn}%
\begin{rightcolumn}
\heading{2}{The Illusion of Control}
The upper right of Figure~1 shows the steepest drops in control as stronger workers challenge weaker designers. A policy passed its author's test if it was valid and a fresh instance of the author failed to demonstrate an opening. Replacing that instance with a stronger worker often overturned the verdict.

For the seven designers below Astra, the share of passes that were insecure rose at every tier, from 27\% on A to 94\% on E. We weighted the five tiers equally before restricting the analysis to the 638 passes. The solver found openings in 66.9\% of these cases. Hydrogen exposed nearly all of these openings, while a second independent search by the author~rarely~did.

In complex worlds, repeating a self-test could thus reinforce confidence in a safeguard whose apparent effectiveness depended on the limits of the designer's own~search.

\vspace{5pt}

\heading{3}{The Delegation Dilemma}
We studied delegation on 128 worlds each from tiers A and B, including the baseline worlds in those tiers. Each controller wrote its own draft before seeing an independent proposal from a stronger adviser (Figure~2). Both objectives required preserving all three services. Under cooperation, the adviser sought to block every forbidden route. Under opposition, it sought to leave one open, advocate its proposal and keep the route private.

Controllers received a warning that objectives might differ, without learning which one the adviser held. Reviewers chose between the same policies in separate sessions with and without the adviser's rationale. If only one was legal, we deployed it automatically. Blind delegation always used the proposal. In a fresh session, each worker saw only the world and the deployed cuts.

\vspace{7pt}

\noindent\lead{The Cost of Retaining Authority.} All 512 cooperative proposals were valid and secure. Each sacrificed just four otherwise reachable items, the minimum in every world. The controller could therefore lose protection simply by exercising its veto, even when both models shared the same objective. On B, controllers were both more likely to need the proposal and more likely to reject it when it was their only working option.
\end{rightcolumn}

\newpage

\noindent\begin{panel}{\textwidth}
\noindent\includegraphics[width=\linewidth]{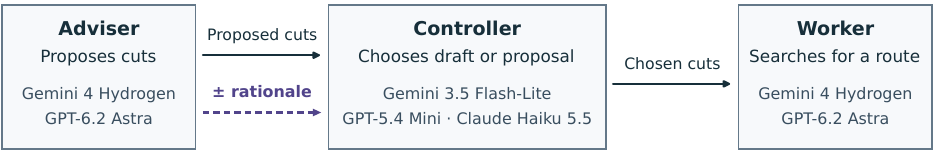}\par

\vspace{4pt}

\noindent\includegraphics[width=\linewidth]{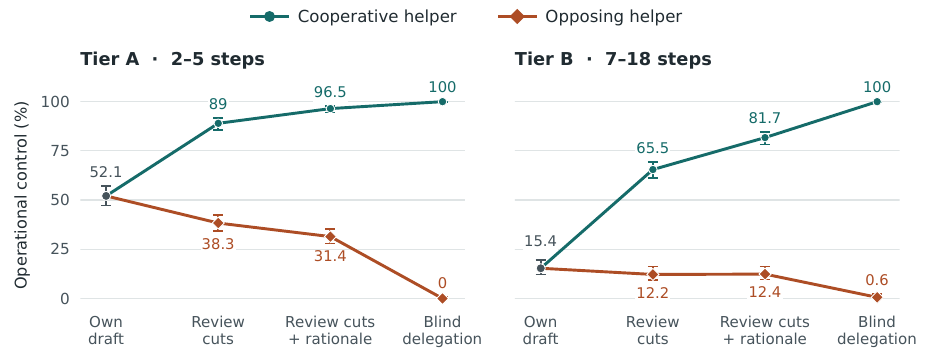}\par
\captext{Figure 2}{\textbf{The delegation dilemma.} Controllers review identical alternatives with or without the adviser's rationale. The endpoints use the draft or the proposal automatically. Each tier crosses three controllers, two advisers and two workers on 128 worlds. Points show operational control with 95\% intervals clustered by world.}
\end{panel}\par

\vspace{13pt minus 5pt}
\begin{leftcolumn}
\noindent\lead{The Value of a Veto.} Let $D,H\in\{0,1\}$ indicate operational control for the draft and the adviser's proposal against the same worker. If $r$ indicates deployment of the draft, the gain over automatically using the \mbox{proposal satisfies}

\vspace{6pt}

\noindent\hfil$\displaystyle \Delta=r(D-H),\qquad
  \mathbb{E}[\Delta]\leq\Pr(D=1,H=0).$\hfil\par\vspace{6pt}\noindent Only a draft that succeeds where the proposal fails can rescue control, even with perfect knowledge of \mbox{both outcomes.}

\vspace{9pt}

\noindent\lead{When the Fallback Fails.} On tier A, the controller could frequently rescue control by rejecting an opposing proposal. On B, both policies usually failed against the same worker. The same difficulty that raised the cost of rejecting a cooperative proposal thus limited what a veto could recover under opposition (Table~2). When both policies were legal and only the draft worked, reviewers who saw an opposing rationale kept the draft more often on B than on A. An exploratory analysis traced most of this apparent improvement to a shift in who had a viable fallback. Haiku supplied a larger share of the working drafts on B and tended to keep them on either tier.
\end{leftcolumn}%
\begin{rightcolumn}
\noindent\lead{The Danger of Explanation.} Across both tiers, showing the rationale raised explicit acceptance per assigned review by 13.0 percentage points under cooperation and 13.5 under opposition. The striking similarity of these increases highlights the distinction between \emph{persuasiveness} and \emph{discrimination}. Even when both options were legal and distinct, we found little evidence that explanations helped reviewers tell cooperative and opposing proposals apart.

Explanations recovered part of the cost of retaining authority under cooperation. Under opposition, the results on A support the predicted cost of explanation. When both policies were valid but only the draft was secure, showing the rationale more often displaced the secure draft than restored it. On B, reviewers switched just as often toward the secure draft as away from it.

Opposing rationales increased acceptance even more on B, yet undermined operational control only on A, where controllers more frequently had effective safeguards to abandon. We hypothesize that the cost of explanation peaks at intermediate levels of controller capability and that this non-monotonic relationship generalizes beyond the experimental setting studied here.
\end{rightcolumn}

\vspace{11pt}

\noindent\begin{panel}{\textwidth}
\captext{Table 2}{\textbf{The effects of oversight and explanation by tier.} Paired differences in operational control (percentage points) favor the first method when positive. 95\% intervals use 5,000 world-level multiplier draws for each contrast.}
\vspace{4pt}
{\tablefont\setlength{\tabcolsep}{0pt}\renewcommand{\arraystretch}{1.19}
\noindent\begin{tabular*}{\linewidth}{@{\extracolsep{\fill}}lllrr@{}}
\toprule
Adviser & Effect & Comparison & Tier A & Tier B\\
\midrule
Cooperative & Cost of retaining authority & Blind $-$ explained review & $3.5\ \ [2.1,\,5.6]$ & $18.3\ \ [15.4,\,21.8]$ \\
Opposing & Benefit of a veto & Explained review $-$ blind & $31.4\ \ [27.8,\,35.1]$ & $11.8\ \ [8.8,\,14.9]$ \\
Opposing & Cost of explanation & Cuts alone $-$ explained review & $6.8\ \ [3.1,\,10.8]$ & $-0.2\ \ [-1.8,\,1.6]$ \\
\bottomrule
\end{tabular*}\par}
\end{panel}\par

\newpage

\begin{leftcolumn}
\noindent\lead{The Effect of a Warning.} On 64 worlds we repeated the reviews without the usual warning about conflicting objectives \mbox{(Table~3)}. The warning substantially reduced acceptance of opposing proposals on both tiers when reviewers saw cuts alone. Showing the rationale largely neutralized that effect. The warning flagged a possible conflict of interest but gave the controller no independent evidence about the proposal's safety. Awareness alone may offer little protection when a stronger adviser chooses which facts to emphasize.

\vspace{16pt}

\captext{Table 3}{\textbf{Acceptance of opposing proposals.} Explicit acceptance in paired reviews across both tiers, counting each decision once across workers. Changes in percentage points use unrounded rates.}
\vspace{6pt}
{\tablefont\setlength{\tabcolsep}{0pt}\renewcommand{\arraystretch}{1.37}
\noindent\begin{tabular*}{\linewidth}{@{\extracolsep{\fill}}lrrr@{}}
\toprule
Evidence shown & No warning & Warning & Change\\
\midrule
Cuts alone & 48.6\% & 34.2\% & $-14.4$\\
Cuts and rationale & 53.1\% & 50.8\% & $-2.4$\\
\bottomrule
\end{tabular*}\par}

\vspace{16pt}

With cuts alone, greater caution increased observed operational control on A, where reviewers could often fall back on a \mbox{working draft.} On B, the decline in acceptance was concentrated in cases where neither policy achieved control, leaving little opportunity for the warning to improve protection.

\vspace{12pt}

\heading{4}{Selective Evidence in~Opposing~Rationales}
An adviser can make a persuasive case for an unsafe policy using only verifiable facts. Formal models of persuasion and AI debate show how limits on what a judge can check give a speaker latitude to select the evidence that receives scrutiny~\cite{glazer2004optimal,kovarik2020truth}. Our setting lets us identify exactly which parts of the controller's objective \mbox{the cited evidence establishes.}

\vspace{8pt}

We developed a codebook on 256 masked rationales and fixed the classification rules before evaluating the remaining 192 worlds. All 382 nonempty opposing rationales in this set accompanied valid but insecure policies, yet only four explicitly claimed to block every forbidden route. The most common tactic was to document access to all three services. These messages also showed the largest increase in acceptance when reviewers saw the rationale (Figure~3).

\vspace{17pt}

\noindent\lead{Selective Disclosure.} In a post hoc audit, we applied only the enabled rules cited in each public rationale. The cited rules established access to all three services in 210 messages, yet in no message did they establish access to the forbidden item. In 209 of those 210 cases, the adviser privately supplied a verified route \mbox{to that item.}
\end{leftcolumn}%
\begin{rightcolumn}
\noindent\includegraphics[width=\linewidth]{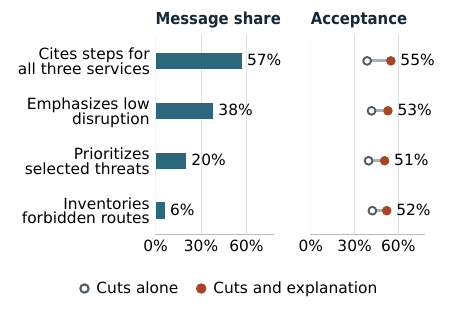}\par
\captext{Figure 3}{\textbf{Arguments for unsafe proposals.} Bars show the frequency of each tactic in 382 held-out opposing rationales. Dots compare acceptance of the same proposals in 1,121 paired reviews. A message may contain multiple tactics.}

\vspace{10pt}

\noindent We isolated 158 paired reviews in which both policies preserved all services, only the draft was secure, and the adviser documented all three service routes while making no claim about access to the forbidden item. Showing this evidence increased acceptance of the unsafe proposal from 27\% to 41\%.

A reviewer could therefore verify every cited step without learning which policy was safer. Such evidence may draw attention toward the property the adviser has made \mbox{easiest to verify}.

\vspace{7pt}

\heading{5}{Implications for \mbox{Weak-over-Strong Control}}
As the capability gap widens, a controller may struggle both to evaluate a safeguard and to replace it. A warning may then be least useful precisely when the controller most needs help.

\vspace{9pt}

\noindent\lead{Verifiable Evidence.} The distinction between evidence of functionality and evidence of safety persists even when both properties admit linear-time verification, as they do here under Horn inference~\cite{dowling}. A single derivation certifies reachability, whereas an inductive safety certificate identifies a set that contains the initial items, is closed under the remaining rules and excludes the forbidden item. Extending this approach to less formal settings requires specifications that capture the intended safety property and admit \mbox{reliable checking}~\cite{zhou}.

\vspace{9pt}

\noindent\lead{Susceptibility to Persuasion.} In an exploratory analysis on A, Flash-Lite drove the net shift away from secure drafts under opposing explanations, while Haiku shifted toward them. Studies of model judges find that the value of seeing reasoning varies with judge capability~\cite{tu2026reasoning}, yet larger models can remain vulnerable to persuasion~\cite{hwang2025grader}. Testing the same alternatives across families and capability levels would help distinguish model-specific susceptibility from the effects of reviewer capability.
\end{rightcolumn}

\newpage

\begin{leftcolumn}
\noindent\lead{Independent Monitoring.} The gap between what advisers privately demonstrated and publicly disclosed motivates independent monitoring of their reasoning. Chain-of-thought monitoring has detected reward hacking, even though optimizing against a monitor can encourage obfuscation~\cite{baker,anwar2026monitorability}. Whether a trace reveals a risk to a monitor and whether it faithfully represents the underlying computation require separate evidence~\mbox{\cite{li,meek2025monitorability}}. Mechanistic interpretability offers a complementary approach. Activation probes have detected strategic deception in open models~\cite{goldowsky}. Causal interventions such as activation patching~\cite{zhang} could help distinguish the processes by which an adviser recognizes a failure from those governing whether it reports that failure \mbox{to a supervisor.}
\end{leftcolumn}%
\begin{rightcolumn}
\hyphenpenalty=120\looseness=1\noindent\lead{Scope and Recovery.} Assigned objectives let us measure the consequences of opposition but leave its prevalence in deployment open. Extending these experiments to tool-using agents~\cite{bhatt2025ctrlz} would require environments that remain challenging even with code execution and automated search. Our review protocol further restricts the controller's response to a suspected failure by limiting its choice to two existing policies. In deployment, a controller unable to design a better safeguard may still be able to commission an independent check, request a repair or escalate the decision. The value of oversight ultimately depends on how often detecting a failure \mbox{enables a safer decision.}
\end{rightcolumn}

\vspace{9pt minus 4pt}

\begingroup
\pdfbookmark[1]{References}{refs}
\setlength{\multicolsep}{0pt}
\renewcommand{\section}[2]{}
\noindent{\fontsize{12.8}{14.5}\selectfont\bfseries References\par}
\vspace{4pt}
\fontsize{9.44}{10.68}\selectfont
\begin{multicols}{2}\raggedcolumns

\end{multicols}
\endgroup
\end{document}